\documentclass{article}

\usepackage{arxiv}

\usepackage[utf8]{inputenc} % allow utf-8 input
\usepackage[T1]{fontenc}    % use 8-bit T1 fonts
\usepackage{hyperref}       % hyperlinks
\usepackage{url}            % simple URL typesetting
\usepackage{booktabs}       % professional-quality tables
\usepackage{amsfonts}       % blackboard math symbols
\usepackage{nicefrac}       % compact symbols for 1/2, etc.
\usepackage{microtype}      % microtypography
\usepackage{lipsum}         % Can be removed after putting your text content
\usepackage{graphicx}
\usepackage{natbib}
\usepackage{doi}

\usepackage{subcaption}
\usepackage{amsmath}
\usepackage{multirow}
\usepackage{placeins}
\usepackage{graphicx}

\newcommand{\orcid}[1]{%
  \href{https://orcid.org/#1}{%
    \includegraphics[height=1.6ex]{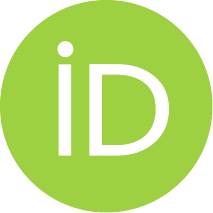}%
  }%
}

\title{On the Compression Signatures of Musical Audio}

\author{%
\begin{minipage}{0.95\textwidth}
\centering
Rafaela Dias\orcid{} $^{1,*}$, Armando J. Pinho\orcid{0000-0002-9164-0016}$^{1,2,3}$,
and Diogo Pratas\orcid{0000-0003-1176-552X}$^{1,2,3,4,*}$
\end{minipage}
\\[0.5em]
{\small\begin{minipage}{\linewidth}\begin{center}
\begin{tabular}{ccc}
$^1$DETI - Department of Electronics, Telecommunications and Informatics,\\ University of Aveiro, 3810-193 Aveiro, Portugal \\
$^2$IEETA - Institute of Electronics and Informatics Engineering of Aveiro, and\\
$^3$LASI - Intelligent Systems Associate Laboratory, and \\
$^4$DoV - Department of Virology, University of Helsinki, 00014 Helsinki, Finland\\
$^*$Corresponding authors: rafaelaesdias@ua.pt and pratas@ua.pt\\
\end{tabular}
\end{center}\end{minipage}}
}

\date{}

\renewcommand{\shorttitle}{On the Compression Signatures of Musical Audio}

\hypersetup{
pdftitle={On the Compression Signatures of Musical Audio},
pdfsubject={Preprint},
pdfauthor={Rafaela Dias, Armando J. Pinho, Diogo Pratas},
pdfkeywords={Data Compression, Algorithmic Complexity, Music Information Retrieval, Genre Classification, Normalised Compression Distance, Machine Learning},
}

\begin{document}
\maketitle

\begin{abstract}
Computational music analysis typically relies on hand-crafted acoustic descriptors, such as mel-frequency cepstral coefficients and rhythmic features, which depend on domain-specific assumptions. In this work, we evaluate lossless data compression as a domain-independent method to measure the structural complexity of music. After benchmarking twelve compression algorithms in a pilot study, we extracted 19 features from 8,000 tracks in the Free Music Archive (FMA) small subset: four Normalised Compression (NC) values from lossless audio codecs (TAK, FLAC, OptimFROG, WavPack), ten from five general-purpose compressors (gzip, bzip2, LZMA, Zstandard, and Brotli, applied to both WAV and MP3 files), and five standard acoustic descriptors. We compared six classifiers on eight-class genre and five-class geographic origin classification tasks and applied the best genre classification model to 30-class subgenre classification. We also used the Normalised Compression Distance (NCD) to compute pairwise similarity matrices, extract compact spectral signatures, and select genre-distinctive tracks for sliding-window complexity analysis (using LZMA, TAK, and bidirectional AR profiles with threshold-based block segmentation). A Multi-Layer Perceptron (MLP) trained on all 19 features reached a mean accuracy of $46.23\% \pm 0.71\%$ on the eight-class genre task, well above the 12.5\% random baseline. TAK, FLAC, and WavPack ranked highest in permutation feature importance, ahead of the conventional acoustic descriptors. Full-track audio NCD saturated near 1.0, partly due to TAK's lack of idempotency. Finally, temporal profiles showed that local NC captures changes in acoustic texture and energy rather than long-range formal repetition, and historical complexity trends may partly reflect changes in mastering practices.
\end{abstract}

% keywords can be removed

\section{Introduction}
\label{sec:introduction}

Music relies on structures such as rhythm, pitch, harmony, and repetition across multiple timescales, from micro-level waveform cycles to macro-level formal sections~\cite{lerdahl1996generative,paulus2010structure}. These structures are the main mechanisms through which music conveys meaning and form. Historically, Music Information Retrieval (MIR) has analysed them using hand-crafted acoustic descriptors, such as spectral, rhythmic, and timbral features designed for specific genres, instruments, or perceptual properties~\cite{downie2003mir,meredith2016music,almeida2022harmonic}. While effective in specific contexts, these methods are limited: they only detect the patterns they were designed to find and may perform poorly on musical styles outside their domain assumptions.

Lossless data compression offers a domain-independent alternative for measuring musical structure. It is grounded in Shannon's information theory~\cite{shannon1948mathematical} and algorithmic (Kolmogorov) complexity~\cite{solomonoff1964inductive,kolmogorov1965approaches,chaitin1966length,bennett1998information,li2004similarity}. The Kolmogorov complexity $K(x)$ of a binary string $x$ is the length of the shortest program $p$ that outputs $x$ and halts on a fixed universal Turing machine $U$, defined as $K(x) = \min_{p: U(p)=x} |p|$. Because $K(x)$ is uncomputable, it is approximated in practice by the compressed size $C(x)$ produced by a real lossless compressor~\cite{meredith2016music,salomon2007compression}. Dividing $C(x)$ by the uncompressed input size $|x|$ in bytes gives the Normalised Compression (NC)
\begin{equation}
    \mathrm{NC}(x) = \frac{C(x)}{|x|}.
    \label{eq:nc}
\end{equation}
NC provides a compressor-dependent estimate of structural complexity, where values near 0 indicate high redundancy and values near 1 indicate little exploitable structure ~\cite{shmulevich2000temporal,cataltepe2007music,lopes2019complexity}. In practice, however, neither bound is strictly exact: real compressors introduce metadata overhead (such as headers and dictionary initialisation), preventing $\mathrm{NC}(x)$ from reaching $0$. Moreover, if the compressor performs poorly on the input data or the file is incompressible, this overhead can make $C(x)$ larger than $|x|$, causing $\mathrm{NC}(x)$ to exceed $1$. In this study, such values are capped at 1. This principle extends to pairs of objects through the Normalised Compression Distance (NCD)~\cite{cilibrasi2005clustering,vitanyi2009nid}
\begin{equation}
    \mathrm{NCD}(x, y) = \frac{C(xy) - \min\{C(x), C(y)\}}{\max\{C(x), C(y)\}},
    \label{eq:ncd}
\end{equation}
where $C(xy)$ is the compressed size of the concatenation of $x$ and $y$. As with NC, compressor overhead or a poorly suited compressor can push NCD values slightly above $1$, which are similarly capped at $1$~\cite{cilibrasi2005clustering,cebrian2005pitfalls}. For NCD to act as a valid normalised metric, the compressor must be \emph{normal}, satisfying idempotency ($C(xx) \approx C(x)$), monotonicity, symmetry, and distributivity up to an additive logarithmic term~\cite{cilibrasi2005clustering,cebrian2005pitfalls}. Compression-based metrics have been applied to visual artworks~\cite{rigau2008aesthetics,sigaki2018history,silva2021paintings}, network security~\cite{wehner2007worms}, authorship attribution~\cite{benedetto2002language}, biological sequences~\cite{pratas2017kolmogorov}, and music clustering~\cite{cilibrasi2005clustering,li2004melody}. However, their systematic evaluation across raw audio formats and modern codecs remains underexplored.

Within MIR, music genre classification is a standard benchmark task.
Following early work by Tzanetakis and Cook~\cite{tzanetakis2002genre}, methods have evolved from classifiers trained on spectral descriptors to deep neural networks operating on spectrograms or raw waveforms~\cite{dieleman2014endtoend,choi2017crnn}, alongside traditional machine learning approaches~\cite{cover1967nearest,fu2011survey}.
The Free Music Archive (FMA) small subset~\cite{defferrard2017fma} provides a balanced benchmark of 8,000 tracks across eight top-level genres.
Baseline classifiers using conventional acoustic features have achieved accuracies of up to $63\%$ on the FMA medium subset~\cite{defferrard2017fma}, although differences in dataset composition and evaluation protocols prevent a direct comparison.
Previous work has also demonstrated the potential of compression-based similarity measures to complement traditional acoustic descriptors in music genre classification~\cite{cataltepe2007music}.

To overcome the limits of domain-specific feature engineering, this study evaluates lossless data compression as a general tool for music analysis. We address three research questions: (Q1) Which musical genres or styles exhibit the highest structural complexity? (Q2) Can sliding-window compression detect recurring local complexity patterns, such as verses, choruses, or textural transitions? (Q3) How has musical complexity evolved over recent decades when measured directly from audio signals? To answer these questions, we benchmark twelve compression algorithms (both general-purpose compressors and lossless audio codecs) in a pilot study and extract 19 features from the 8,000 tracks of the FMA small dataset. We then compare six machine learning classifiers on genre, subgenre, and geographic origin tasks, evaluate the practical limits of audio NCD, and analyse intra-track temporal complexity using directional sliding windows and threshold-based block segmentation.

\section{Methodology}
\label{sec:methodology}

\subsection{Dataset and Preprocessing}
\label{subsec:dataset}

This study uses the FMA dataset~\cite{defferrard2017fma}. Audio files were taken from the \texttt{fma\_full} release (106,574 untrimmed tracks across 161 genres, totalling about 879~GiB) because it keeps tracks at their original duration, unlike standard FMA subsets that provide 30-second clips. To maintain class balance without synthetic weighting or resampling, we restricted the analysis to the FMA \emph{small} subset. This partition contains 8,000 tracks evenly distributed across eight top-level genres (Electronic, Experimental, Folk, Hip-Hop, Instrumental, International, Pop, and Rock, with 1,000 tracks per genre)~\cite{defferrard2017fma}. All source files are encoded in MP3, mostly at 128, 192, or 256~kbps. Metadata was cleaned and merged using Pandas~\cite{mckinney2010pandas}, keeping genre hierarchies, artist locations, and album release dates for the subgenre, geographic, and temporal analyses.

Because compression metrics operate directly on the audio bitstream, we ran a control experiment on five tracks to test whether decoding MP3 files to uncompressed Pulse Code Modulation (PCM) WAV introduces bias into NC values~\cite{brandenburg1999mp3}. For each track, we compared the original lossless WAV file against three WAV files obtained by encoding the original audio to MP3 at high (LAME \texttt{-V0}, 220 to 260~kbps), medium (\texttt{-V4}, 140 to 185~kbps), and low (\texttt{-V9}, 45 to 85~kbps) variable bitrates and decoding them back to WAV with FFmpeg. All four versions were compressed across our compressor suite to check sensitivity to MP3 encoding quality.

\subsection{Compression-Based Feature Extraction}
\label{subsec:feature_extraction}

Before processing the full dataset, we conducted a pilot study on five tracks randomly selected from the FMA (decoded from MP3 to mono, 44,100~Hz, 16-bit PCM WAV) to benchmark twelve algorithms on compressed file size, runtime, and peak memory usage. We tested six general-purpose lossless compressors, namely gzip~\cite{deutsch1996gzip}, bzip2~\cite{sewardbzip2}, the Lempel-Ziv-Markov chain Algorithm (LZMA, via \texttt{xz})~\cite{pavlovlzma}, Zstandard (\texttt{zstd})~\cite{collet2021zstandard}, PAQ8px (levels 1 to 8)~\cite{mahoney2013compression}, and AR, an evolution of JARVIS3~\cite{sousa2024jarvis3}, alongside six lossless audio codecs: FLAC~\cite{coalsonflac}, ALAC~\cite{apple2011alac}, WavPack~\cite{bryantwavpack}, OptimFROG~\cite{ghidooptimfrog}, Monkey's Audio (APE)~\cite{ashlandmonkey}, and TAK~\cite{beckertak}. Although PAQ8px achieved the smallest compressed sizes among general-purpose compressors, it took 25 to 30 minutes per track and was excluded as impractical at scale. ALAC and APE were also excluded because they offered no clear advantage over the remaining audio codecs. AR was used for the bidirectional temporal complexity analysis rather than for the classification feature set.

Based on the pilot results, we ran two extraction pipelines across all 8,000 tracks of the FMA small subset. The first pipeline decoded each track to mono, 44,100~Hz, 16-bit PCM WAV and computed four NC features using TAK, FLAC, WavPack, and OptimFROG, along with five standard acoustic descriptors via \texttt{librosa}: root-mean-square (RMS) amplitude, dominant frequency (Fast Fourier Transform (FFT) magnitude peak), spectral centroid, zero-crossing rate (ZCR), and estimated tempo in beats per minute. To test the effect of audio length on compressibility, this pipeline was run on five segment durations (30, 60, 90, 120~seconds, and full track length). The second pipeline applied five general-purpose compressors, namely gzip, bzip2, LZMA, Zstandard, and Brotli~\cite{alakuijala2016brotli} (added after the pilot), at fixed high-compression settings (gzip \texttt{-9}, bzip2 \texttt{-9}, LZMA \texttt{-9}, Zstandard \texttt{--ultra -22}, and Brotli \texttt{-q 6}) to both the decoded WAV file and the original MP3 file, producing ten additional NC features per track. Combining both pipelines produced the 19-feature set listed in Table~\ref{tab:features}.

\begin{table}[htbp]
\centering
\caption{Complete feature set extracted per track (19 features in total).}
\label{tab:features}
\begin{tabular}{lll}
\hline
\textbf{Category} & \textbf{Algorithms / Source} & \textbf{Input Format} \\
\hline
Audio codec NC (4) & TAK, FLAC, WavPack, OptimFROG & WAV (PCM) \\
General-purpose NC (5) & gzip, bzip2, LZMA, Zstandard, Brotli & WAV (PCM) \\
General-purpose NC (5) & gzip, bzip2, LZMA, Zstandard, Brotli & MP3 \\
Acoustic descriptors (5) & \texttt{librosa} (RMS, dominant freq., centroid, ZCR, tempo) & WAV (PCM) \\
\hline
\end{tabular}
\end{table}

\subsection{Genre, Subgenre, and Geographic Classification}
\label{subsec:classification}

For supervised classification, we targeted the eight balanced top-level genres using a stratified 60/20/20 train/validation/test split in \texttt{scikit-learn}~\cite{pedregosa2011scikit}. All features were standardised to zero mean and unit variance using parameters fitted only on the training set. We evaluated models on the test set using classification accuracy, macro-averaged one-vs-rest Area Under the Receiver Operating Characteristic curve (AUC-ROC), and macro-averaged Area Under the Precision-Recall Curve (AUC-PRC).

First, we compared six classifiers via validation grid search: $k$-NN~\cite{cover1967nearest}, Support Vector Machine (SVM), XGBoost~\cite{chen2016xgboost}, Gaussian Naive Bayes (GNB), Multi-Layer Perceptron (MLP), and AdaBoost. These baseline models were trained on 12 features: raw and normalised track duration, WAV file size, the four audio codec NC features, and the five acoustic descriptors. Next, we selected the best model (MLP) for a refined experiment using all 19 features (Table~\ref{tab:features}) and a larger hyperparameter grid (hidden layers up to $(512, 256, 128)$, ReLU and $\tanh$ activations, $L_2$ regularisation, constant and adaptive learning rates, and early stopping with a patience of 20 epochs). To ensure reliable results, we retrained and evaluated the optimal architecture across five random seeds ($42, 123, 7, 2024, 99$), reporting the mean and standard deviation. Feature contributions were measured using permutation importance~\cite{altmann2010permutation}.

We also ran two secondary classification tasks using the same stratified protocol. For geographic origin classification, all six classifiers were trained across the five random seeds to predict the artist's continent of origin, obtained via rule-based geocoding of metadata location strings (keeping continents with at least 30 tracks). For fine-grained subgenre classification, the refined MLP was trained across the five random seeds using the 14 compression-based NC features to classify direct child subgenres of the eight main genres (keeping 30 subgenres with at least 30 tracks).

\subsection{NCD-Based Similarity Analysis}
\label{subsec:ncd}

To measure pairwise similarity directly without feature engineering, we built an $80 \times 80$ NCD matrix (Eq.~\ref{eq:ncd}) from a balanced sample of 80 tracks (10 per genre). We initially used TAK because it achieved the highest single-file compression efficiency on audio. Because concatenating two WAV files directly leaves an invalid 44-byte header in the middle of the stream, we removed the individual PCM headers, joined the raw audio samples, and created a single valid WAV header before compression. To check whether the compressors satisfy some normality axioms required by NCD theory~\cite{cilibrasi2005clustering,cebrian2005pitfalls}, we ran a self-concatenation test comparing $C(x)$ and $C(xx)$ for both TAK and LZMA.

Based on these results, TAK was replaced by LZMA (\texttt{xz --format=lzma --best}), which compresses in-memory byte concatenations directly via standard input and output~\cite{ziv1977universal,pavlovlzma}. Using the full-length LZMA NCD matrix, we computed each track's mean distance to the other tracks in its genre and selected the two most distant tracks per genre (16 tracks in total) as \emph{genre-distinctive} reference probes. These 16 probes were then used in two experiments. First, we computed full-length LZMA NCD between all 8,000 tracks and the 16 probes ($\approx 128{,}000$ pairs) and added these 16 values as features to the MLP classifier. Second, we extracted a compact spectral text signature (\texttt{.sig}) for each track using a 10-second sliding window with $50\%$ overlap (at 22,050~Hz), applying a real-valued FFT~\cite{cooley1965fft,harris2020numpy} to record the top three non-DC frequency peaks (in Hz) per window. We then computed pairwise NCD between each probe's signature and all other track signatures using LZMA, bzip2, Zstandard, and zlib.

\subsection{Temporal Complexity Analysis}
\label{subsec:temporal}

To study how musical complexity changes over time within a track, we applied a sliding window of length $k$ seconds and step size $s$ (as a percentage of $k$) to the 16 genre-distinctive tracks using LZMA and TAK ($k \in \{1, 2, 5\}$~seconds, $s = 50\%$). TAK compressed each window independently inside a minimal WAV header. LZMA was tested in two modes: a static mode (compressing each window independently) and an incremental mode that preserves dictionary history from earlier parts of the track~\cite{ziv1977universal,pavlovlzma}, defined as
\begin{equation}
    \mathrm{NC}(w_i) = \frac{C(\mathrm{prefix}_i w_i) - C(\mathrm{prefix}_i)}{|w_i|},
    \label{eq:incremental_nc}
\end{equation}
where $w_i$ is the $i$-th window and $\mathrm{prefix}_i$ is all audio from the start of the track up to $w_i$. We also averaged these trajectories per genre to compare macro-level temporal profiles.

To test whether compression depends on playback direction, we ran a bidirectional analysis with the AR audio compressor, an evolution of JARVIS3~\cite{sousa2024jarvis3},  which outputs per-sample information content in bits. Each full track was compressed forward and then in sample-reversed order (re-aligned to the original timeline). From these two curves, we took the pointwise minimum profile ($\mathrm{NC}_{\min}$) and computed windowed averages ($k \in \{1, 2\}$~s with $s = 50\%$, and $k = 3$~s with $s = 25\%$). Finally, to check if local complexity shifts align with musical sections (such as intros, breakdowns, and main sections), we smoothed the $\mathrm{NC}_{\min}$ curves ($k = 3$~s, $s = 25\%$) with a 1-second moving average and partitioned them using one-dimensional $k$-means clustering ($k = 2$). Using the midpoint between cluster centres as a threshold and a standard-deviation hysteresis margin to avoid rapid switching, consecutive windows were grouped into low-NC and high-NC blocks (merging blocks shorter than 10~seconds into their longest neighbour) and compared against manual auditory annotations.

\section{Results and Discussion}
\label{sec:results}

\subsection{Audio Format Validation and Compressor Selection}
\label{subsec:results_pilot}

The format validation experiment showed that WAV files decoded from high-quality (LAME \texttt{-V0}) and medium-quality (\texttt{-V4}) MP3s produced compressed sizes nearly identical to the original WAV baseline across all compressors. In contrast, WAV files decoded from low-bitrate MP3s (\texttt{-V9}, 45 to 85~kbps) yielded much smaller compressed files, because aggressive psychoacoustic quantisation permanently removes high-frequency content and reduces signal entropy~\cite{brandenburg1999mp3}. Since most tracks in the FMA small subset are encoded at 128 to 256~kbps~\cite{defferrard2017fma}, decoding MP3 to WAV introduces negligible bias into NC measurements.

\begin{figure}[htbp]
    \centering
    \includegraphics[width=0.7\textwidth]{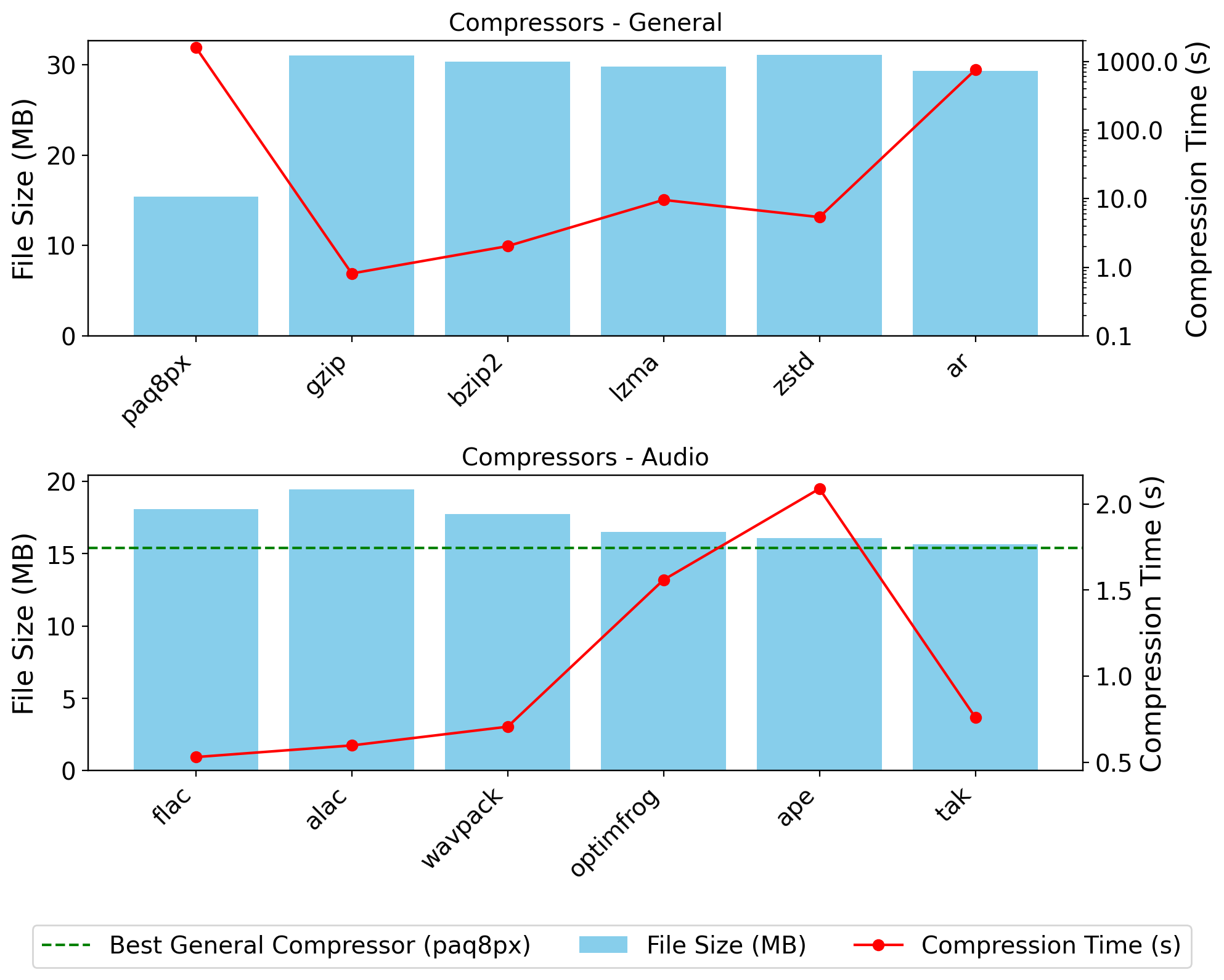}
    \caption{Average compressed file size (MB) and execution time (s) across the five pilot tracks for specialised lossless audio codecs compared against the PAQ8px baseline.}
    \label{fig:pilot_compressors}
\end{figure}

In the compressor selection pilot, PAQ8px achieved the smallest compressed files among general-purpose compressors (about 15~MB on average, compared to roughly 30~MB for gzip, bzip2, LZMA, and Zstandard). However, it took 25 to 30 minutes per track and used over 1,500~MB of peak RAM, making it impractical at dataset scale. As shown in Fig.~\ref{fig:pilot_compressors}, specialised audio codecs consistently produced smaller files than dictionary-based general-purpose tools by exploiting short-range linear prediction between samples~\cite{salomon2007compression}. In particular, TAK matched the PAQ8px baseline in under 1~second per track using less than 20~MB of RAM. We therefore selected TAK, FLAC, WavPack, and OptimFROG as the audio codec suite, alongside gzip, bzip2, LZMA, Zstandard, and Brotli as the general-purpose suite.

\subsection{Exploratory Analysis of Musical Complexity}
\label{subsec:results_exploratory}

\begin{figure}[htbp]
    \centering
    \includegraphics[width=0.7\textwidth]{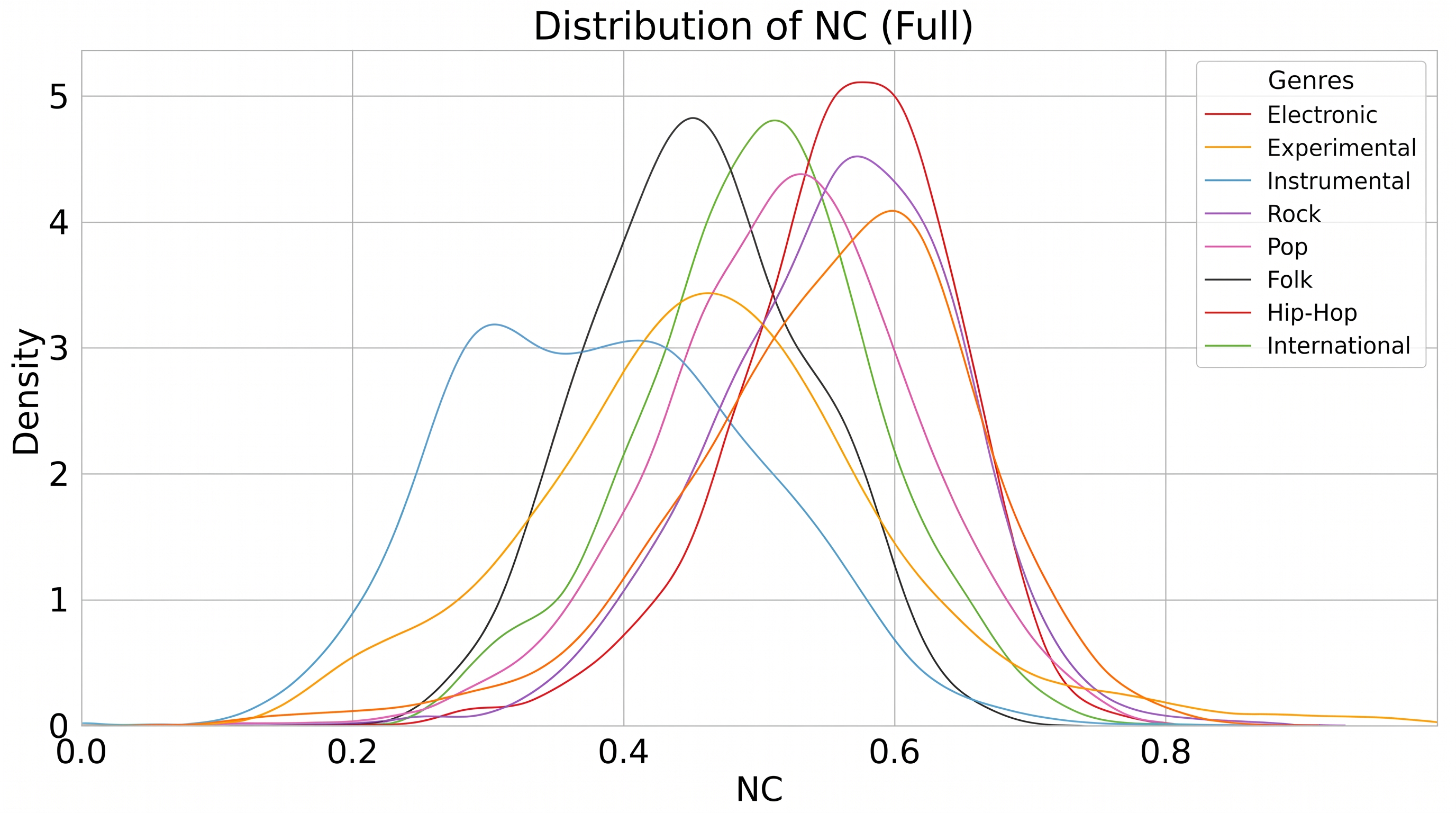}
    \caption{KDE of full-track NC distributions across the eight top-level genres.}
    \label{fig:kde_genres}
\end{figure}

Analysing the LZMA NC values across the eight top-level genres revealed clear structural differences (Fig.~\ref{fig:kde_genres}). Rock, Hip-Hop, and Electronic showed the highest mean NC values (around $0.55$ to $0.56$), suggesting greater variation and less repetitive structure. In contrast, Instrumental and Folk showed the lowest values ($\approx 0.39$ and $0.45$), reflecting more repetitive or regular patterns. Because NC is also sensitive to recording amplitude, part of these differences may come from production and mastering levels rather than musical structure alone. The Kernel Density Estimation (KDE) distributions also show differences in how uniform each genre is: Hip-Hop had a narrow peak around $\mathrm{NC} \approx 0.58$, while Experimental had a wide, flat distribution spanning roughly $0.20$ to $0.80$, reflecting its stylistic diversity. Across all genres, average NC increased with segment duration (30, 60, 90, 120~s, and full tracks), confirming the need to use fixed durations when comparing absolute compressibility.

\begin{figure}[htbp]
    \centering
    \includegraphics[width=0.7\textwidth]{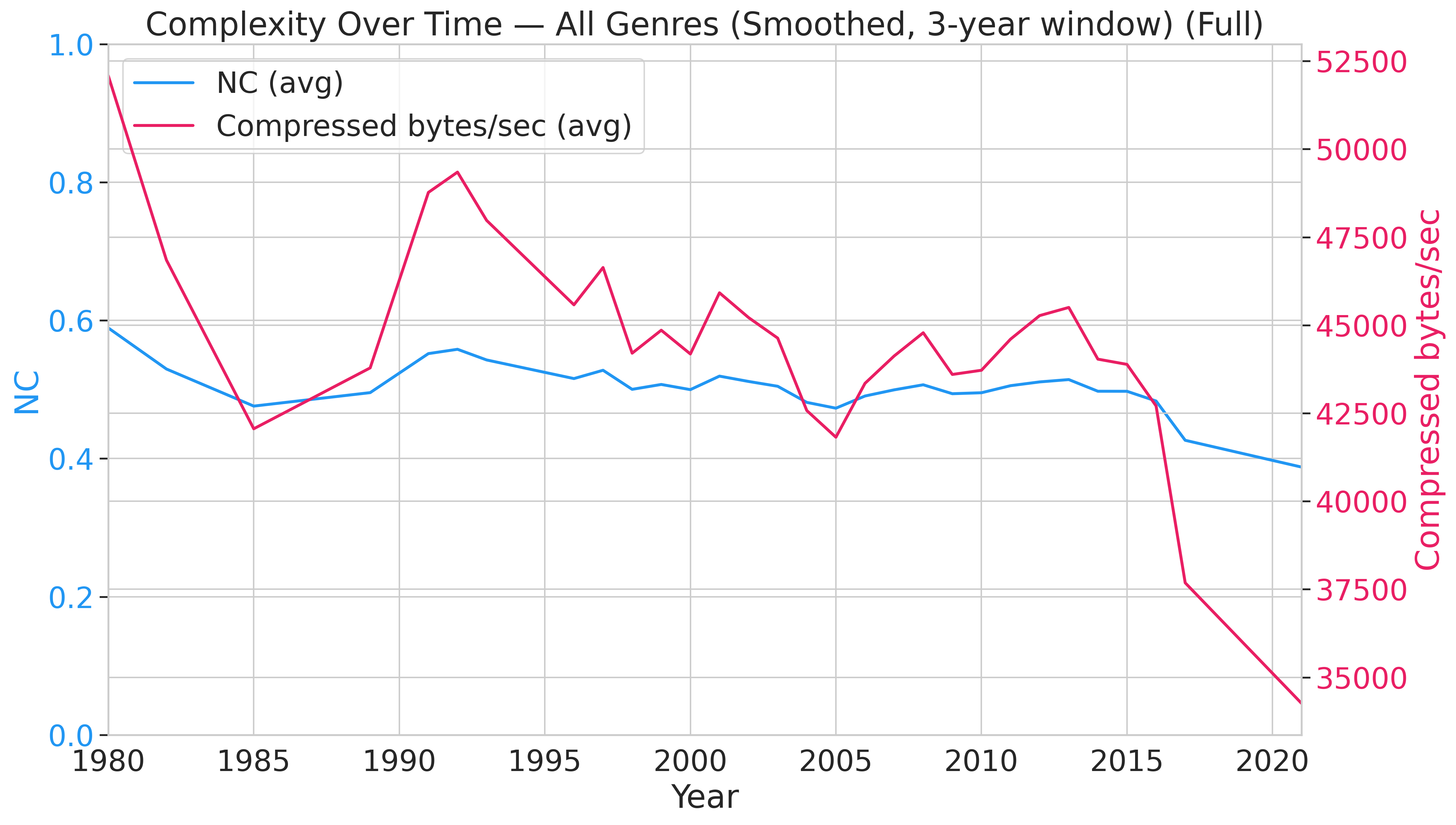}
    \caption{Three-year rolling average of aggregate mean NC (blue) versus compressed bytes per second (pink) across all genres from 1980 to 2020.}
    \label{fig:temporal_dual_axis}
\end{figure}

Longitudinal analysis from 1980 onwards (Fig.~\ref{fig:temporal_dual_axis}) showed a gradual decline in overall NC, especially after 2015, alongside genre-specific trends such as a drop in Instrumental during the early 2000s and a brief rise in Experimental around 2006 to 2008. However, the subset contains far fewer tracks from recent years, so the post-2015 decline must be interpreted with caution. Although the original FMA dataset was released in 2017, the presence of a small number of entries with later release dates suggests that subsequent metadata updates or inconsistencies may exist. Both NC and compressed bytes per second decreased after 2015. Compressed bytes per second measures absolute information density and is affected by recording amplitude and dynamic range compression from loudness-maximised mastering, known as the Loudness War~\cite{vickers2010loudness,devine2013imperfect,deruty2014dynamic}. This process reduces dynamic variance and changes the distribution of PCM sample residuals without adding musical complexity. Therefore, long-term changes in raw audio NC likely combine compositional evolution with changing audio engineering practices. Since loudness was not measured directly, the exact effect of mastering remains to be quantified.

\subsection{Genre, Subgenre, and Geographic Classification}
\label{subsec:results_classification}

Pearson correlation analysis of the 14 compression features showed strong correlations within the four WAV audio codecs (all based on linear predictive coding) and within the five WAV general-purpose compressors. Correlation was much lower between WAV-applied and MP3-applied compressors, because MP3 encoding discards perceptually masked frequencies before lossless compression, providing a different structural representation.

Table~\ref{tab:classification_summary} summarises the classification results across all experiments. In the initial six-model comparison on the 12-feature baseline (seed 42), the MLP achieved the highest test accuracy ($44.39\%$) and macro AUC-ROC ($0.8065$), outperforming XGBoost ($40.74\%$) and SVM ($40.67\%$). Using the complete 19-feature set and tuning the MLP architecture (a $(512, 256, 128)$ topology with $\tanh$ activation) improved performance across the five random seeds to a mean accuracy of $46.23\% \pm 0.71\%$, AUC-ROC of $0.8165 \pm 0.0030$, and AUC-PRC of $0.4718 \pm 0.0114$. Baseline classifiers using conventional acoustic features have achieved accuracies of up to $63\%$ on the FMA medium subset~\cite{defferrard2017fma}. Although differences in dataset composition and evaluation protocols prevent a direct comparison, our accuracy of $46.23\%$, obtained primarily from scalar compression ratios, is substantially above the $12.50\%$ random baseline, suggesting that musical genres exhibit distinct compression signatures.

\begin{table}[htbp]
\centering
\caption{Summary of classification performance on the held-out test set across tasks and model configurations (multi-seed experiments report the mean over five random seeds: $42, 123, 7, 2024, 99$). For the geographic task, only the two best of the six classifiers are shown.}
\label{tab:classification_summary}
\begin{tabular}{llccc}
\toprule
\textbf{Task / Experiment} & \textbf{Model} & \textbf{Test Acc. (\%)} & \textbf{AUC-ROC} & \textbf{AUC-PRC} \\
\midrule
\multirow{6}{*}{8-Genre Baseline (12 feat., seed 42)} 
 & $k$-NN & 35.97 & 0.7441 & 0.3567 \\
 & SVM & 40.67 & 0.7891 & 0.4008 \\
 & XGBoost & 40.74 & 0.7880 & 0.4092 \\
 & GNB & 29.38 & 0.7222 & 0.2925 \\
 & AdaBoost & 36.12 & 0.7439 & 0.3248 \\
 & MLP (Baseline) & 44.39 & 0.8065 & 0.4475 \\
\midrule
8-Genre Refined (19 feat., 5 seeds) & MLP (Refined) & \textbf{46.23} & \textbf{0.8165} & \textbf{0.4718} \\
8-Genre + NCD Probes (35 feat., 5 seeds) & MLP + NCD & 42.12 & 0.7893 & 0.4151 \\
\midrule
30-Subgenre Task (14 NC feat., 5 seeds) & MLP & 38.84 & 0.8283 & 0.3027 \\
\midrule
\multirow{2}{*}{Geographic Origin (5 continents, 5 seeds)} 
 & SVM & 63.56 & 0.6578 & 0.2998 \\
 & MLP & 63.56 & 0.6689 & 0.3012 \\
\bottomrule
\end{tabular}
\end{table}

Permutation feature importance rankings (Table~\ref{tab:feature_importance}) support this finding. In the refined 19-feature MLP, the top nine features were all WAV-based NC metrics, led by \texttt{nc\_tak\_wav} ($0.3009$), \texttt{nc\_flac\_wav} ($0.2811$), and \texttt{nc\_wavpack\_wav} ($0.2697$), followed closely by the general-purpose WAV compressors. None of the conventional acoustic descriptors reached the top ten, even though the spectral centroid was the most important feature on average in the 12-feature baseline comparison. This indicates that short-range waveform regularity between samples, as captured by linear predictive audio codecs, identifies genre better than global spectral summaries in this compact feature space.

\begin{table}[htbp]
\centering
\caption{Top 5 permutation feature importances (mean accuracy drop $\pm$ standard deviation across five random seeds) for the 8-class Genre task (19 features) and 30-class Subgenre task (14 NC features).}
\label{tab:feature_importance}
\begin{tabular}{clclc}
\hline
\textbf{Rank} & \textbf{8-Genre Feature} & \textbf{Importance} & \textbf{30-Subgenre Feature} & \textbf{Importance} \\
\hline
1 & \texttt{nc\_tak\_wav} & $0.3009 \pm 0.0058$ & \texttt{nc\_wavpack\_wav} & $0.2625 \pm 0.0275$ \\
2 & \texttt{nc\_flac\_wav} & $0.2811 \pm 0.0055$ & \texttt{nc\_bzip2\_wav} & $0.2590 \pm 0.0317$ \\
3 & \texttt{nc\_wavpack\_wav} & $0.2697 \pm 0.0135$ & \texttt{nc\_tak\_wav} & $0.2571 \pm 0.0204$ \\
4 & \texttt{nc\_bzip2\_wav} & $0.2575 \pm 0.0211$ & \texttt{nc\_flac\_wav} & $0.2479 \pm 0.0216$ \\
5 & \texttt{nc\_lzma\_wav} & $0.2574 \pm 0.0117$ & \texttt{nc\_lzma\_wav} & $0.2438 \pm 0.0342$ \\
\hline
\end{tabular}
\end{table}

When extending the task to 30 subgenres ($3{,}235$ tracks), mean accuracy dropped to $38.84\% \pm 1.92\%$ while macro AUC-ROC reached $0.8283 \pm 0.0131$, with WavPack, bzip2, TAK, and FLAC again ranking highest (Table~\ref{tab:feature_importance}). The high AUC-ROC shows that the features still rank classes well across finer categories, while the lower accuracy shows that whole-track compression captures broad textural patterns rather than subtle production details separating closely related subgenres~\cite{cilibrasi2005clustering}. In the geographic origin task ($3{,}761$ tracks across five continents), the $63.56\%$ accuracy achieved by SVM and MLP is largely due to class imbalance: North America ($2{,}320$ tracks, $61.7\%$) and Europe ($1{,}153$ tracks, $30.7\%$) dominate the dataset, and simply predicting North America for every track yields $61.7\%$ accuracy. The low macro AUC-PRC ($\approx 0.30$) confirms that audio compressibility reflects global genre styles rather than artist geography.

\subsection{The Limits of Compression-Based Similarity (NCD)}
\label{subsec:results_ncd}

\begin{figure}[htbp]
    \centering
    \includegraphics[width=1\textwidth]{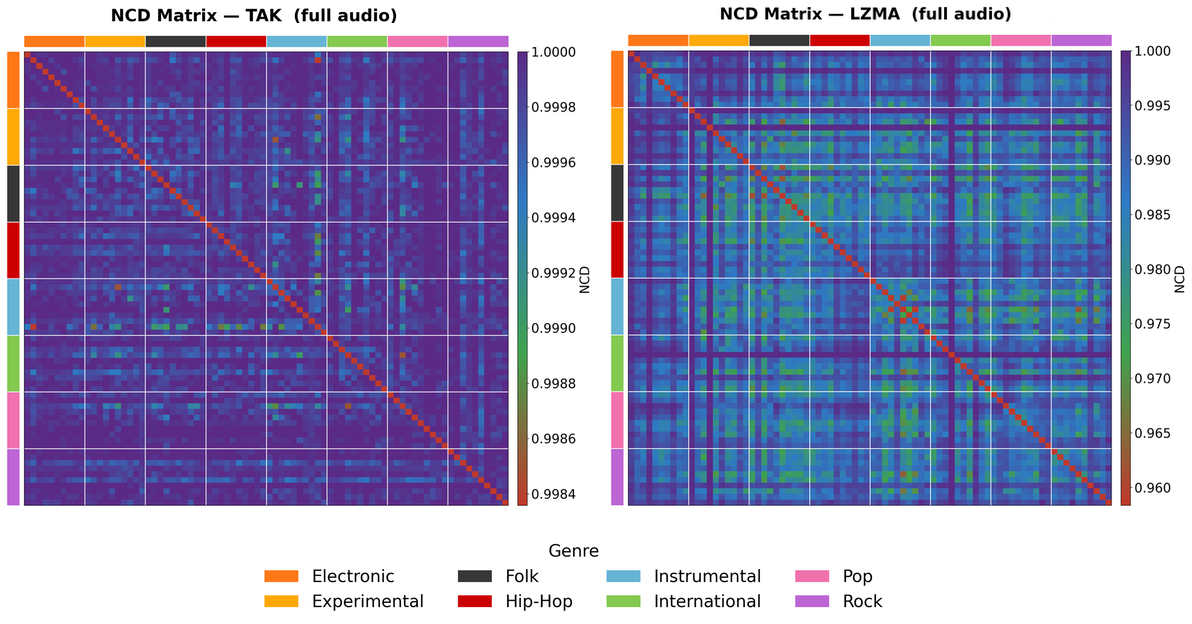}
    \caption{Pairwise $80 \times 80$ NCD matrices sorted by genre on full-length audio: (left) TAK audio codec, saturating in $[0.9984, 1.0000]$ due to idempotency failure; (right) LZMA general-purpose compressor, concentrating in $[0.958, 1.000]$.}
    \label{fig:ncd_matrices}
\end{figure}

The pairwise NCD experiments produced a clear set of negative results for full-length raw audio (Fig.~\ref{fig:ncd_matrices}). Even after stripping intermediate WAV headers to form valid concatenated PCM streams, the $80 \times 80$ TAK NCD matrix saturated between $[0.9984, 1.0000]$ (Fig.~\ref{fig:ncd_matrices}, left). The self-concatenation test explained why: for a representative track $x$, TAK gave $C(x) \approx 2.66$~MB and $C(xx) \approx 5.32$~MB ($C(xx) \approx 2C(x)$), violating the idempotency property required of a normal compressor~\cite{cilibrasi2005clustering,cebrian2005pitfalls}. Because linear predictive codecs model each sample strictly from its immediate neighbours without a global dictionary~\cite{salomon2007compression}, TAK cannot detect macro-level repetition when compressing the second copy of $x$.

In contrast, for this experiment, LZMA satisfied idempotency almost perfectly ($C(x) \approx 7.042$~MB vs.\ $C(xx) \approx 7.043$~MB), because its sliding dictionary encodes the repeated half as a short pointer~\cite{ziv1977universal,pavlovlzma}. However, for distinct full-length WAV tracks (often larger than 30~MB each), the NCD matrix still concentrated heavily in $[0.958, 1.000]$ (Fig.~\ref{fig:ncd_matrices}, right), reflecting the lack of exact byte-level repetition between different PCM recordings. Adding the 16 full-length LZMA NCD features to the MLP classifier lowered test accuracy from $46.23\%$ to $42.12\%$ (Table~\ref{tab:classification_summary}), as near-constant values around $1.0$ added noise without useful variance. Only one probe feature (\texttt{ncd\_to\_113294}) entered the top 10 importance ranking, at rank 10 ($0.0861$). By contrast, the compact FFT text signature (\texttt{.sig}) reduces a 4-minute track to about 47 lines of dominant frequency peaks, discarding raw waveform variance to focus on dominant spectral content, though its classification utility remains to be tested. Overall, audio NCD faces a clear trade-off: specialised audio codecs violate normality by design, while, for the test made, dictionary compressors respecting the idempotency property find little shared byte-level structure across raw PCM streams.

\subsection{Intra-Track Temporal Complexity and Segmentation}
\label{subsec:results_temporal}

\begin{figure}[htbp]
    \centering
    \includegraphics[width=0.75\textwidth]{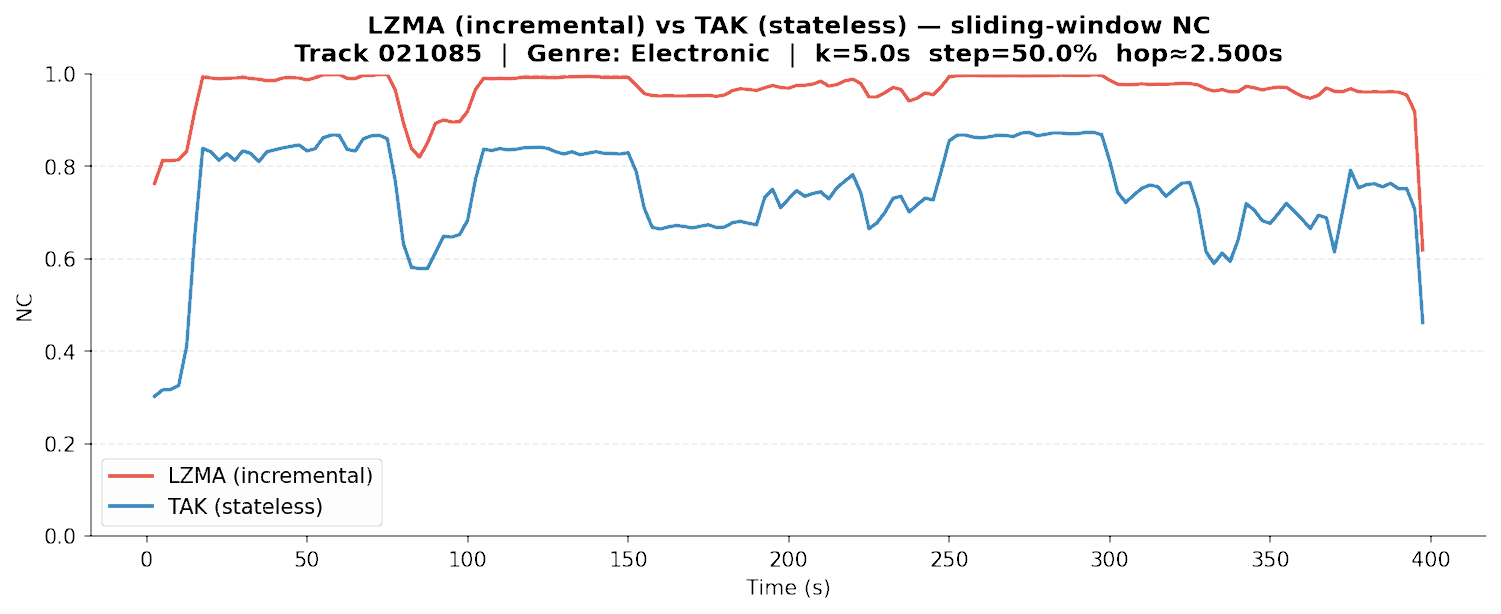}
    \caption{Comparison of LZMA incremental versus TAK stateless sliding-window NC ($k=5$~s, $s=50\%$) on Electronic track \texttt{021085}.}
    \label{fig:lzma_vs_tak}
\end{figure}

Applying sliding-window NC to the 16 genre-distinctive tracks revealed two main properties of local audio complexity. First, the incremental LZMA method (Eq.~\ref{eq:incremental_nc}) and the static independent-window LZMA produced nearly identical curves. This shows that at window scales of $1$ to $5$~seconds, compressibility depends mainly on local sample regularity inside each window rather than long-range dictionary history. As a result, sliding-window NC cannot detect the return of a verse or chorus as a drop in marginal complexity. Second, comparing stateless TAK and LZMA trajectories (Fig.~\ref{fig:lzma_vs_tak}) showed that while TAK operates at a lower absolute NC level, both compressors follow the same overall shape, rising during dense full-band passages and falling during sparse introductions, breakdowns, and fade-outs. Per-genre averages, based on only two tracks per genre and therefore indicative rather than representative, showed consistently high NC in Rock, Electronic, and Hip-Hop with LZMA, compared to wide variation between tracks in Experimental.

\begin{figure}[htbp]
    \centering
    \includegraphics[width=0.85\textwidth]{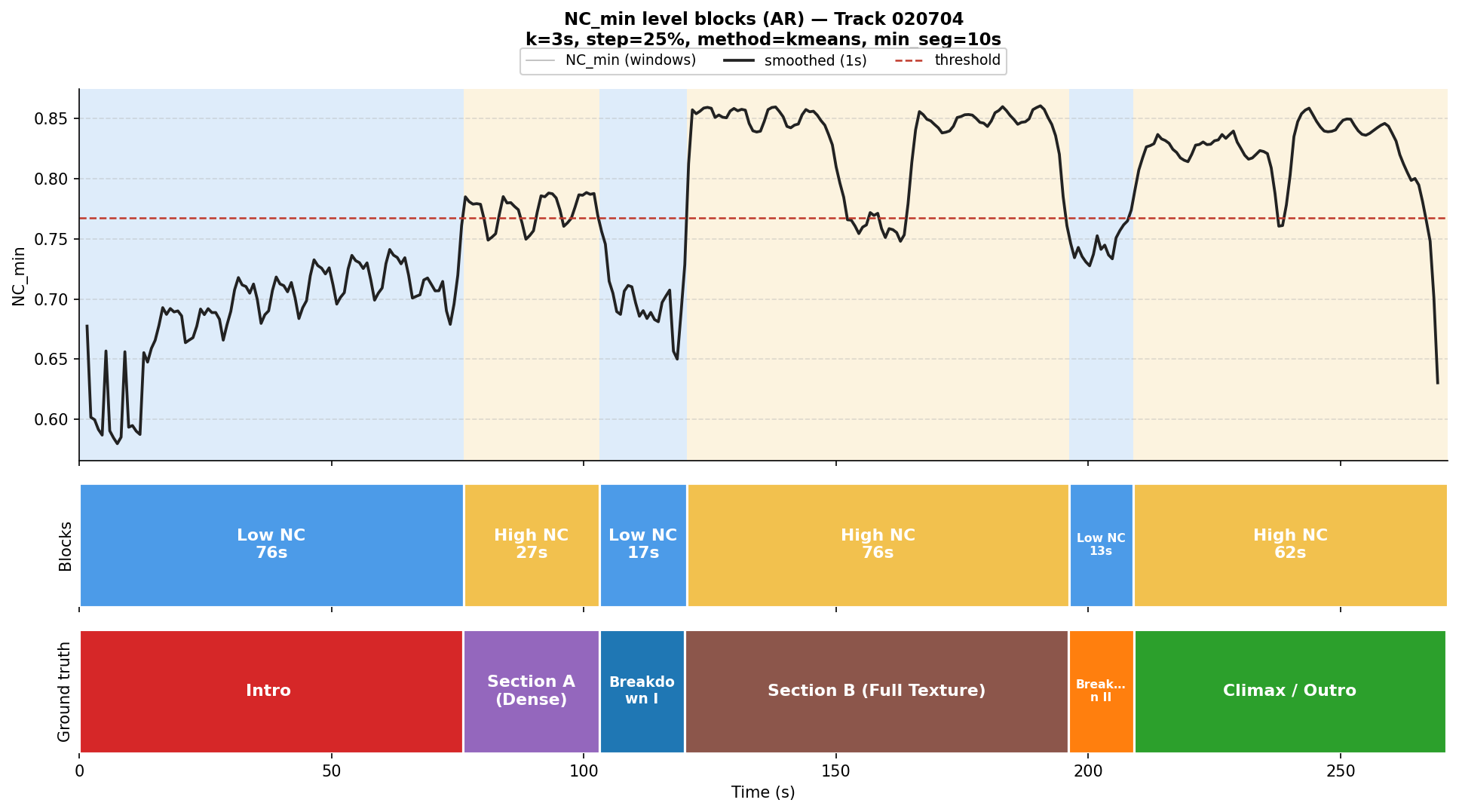}
    \caption{Threshold-based $k$-means block segmentation of the bidirectional AR minimum profile ($\mathrm{NC}_{\min}$, $k=3$~s, $s=25\%$) aligned against structural annotations derived from auditory inspection of track \texttt{020704}.}
    \label{fig:segmentation_020704}
\end{figure}

In the bidirectional analysis, window-level LZMA and TAK produced identical forward and backward curves because each window was compressed independently. In contrast, compressing the full track in both directions with the AR compressor produced distinct forward and backward profiles that shared the same overall outline but differed in local amplitude. Applying 1D $k$-means threshold segmentation to the smoothed pointwise minimum profile ($\mathrm{NC}_{\min}$) divided tracks with strong textural contrasts into clear macro-structural blocks. On Rock track \texttt{003840} (threshold $\approx 0.41$), segmentation separated five blocks matching the sparse ambient intro (36~s), theme entry (16~s), brief pause (11~s), dense main body (329~s), and sparse outro (97~s). On track \texttt{020704} (threshold $\approx 0.77$, Fig.~\ref{fig:segmentation_020704}), six alternating blocks closely followed the structure of the track: sparse intro/build-up, dense Section A, Breakdown I, full-texture Section B, Breakdown II, and final climax/outro. However, these two tracks were exceptions among the 16 tested. For most tracks, segmentation yielded only one or two broad blocks, typically separating lead-in silence or sparse passages from the main recording. This confirms that local NC segmentation detects changes in acoustic density and instrumentation rather than semantic song sections of similar energy~\cite{paulus2010structure}.

\FloatBarrier

\section{Conclusion}
\label{sec:conclusion}

This study evaluated lossless data compression as a domain-independent method to measure the structural complexity of music audio. By benchmarking twelve compression algorithms in a pilot study, extracting NC features from nine compressors across 8,000 tracks in the FMA small subset, and analysing pairwise NCD and sliding-window profiles, we established both the potential and the limits of this approach.

Our findings directly answer our three research questions. First, musical genres show distinct algorithmic complexity signatures (Q1): Rock, Hip-Hop, and Electronic yielded the highest mean NC and Instrumental the lowest. An MLP trained on all 19 features reached $46.23\% \pm 0.71\%$ accuracy (AUC-ROC $0.8165 \pm 0.0030$), led by linear predictive audio codecs (TAK, FLAC, and WavPack)~\cite{salomon2007compression}. Second, at 1 to 5~second scales, local NC tracks changes in acoustic texture and energy rather than long-range section repetition such as verses or choruses (Q2)~\cite{paulus2010structure}. Third, longitudinal analysis from 1980 onwards showed a post-2015 decline in NC, though this trend relies on few recent tracks and may partly reflect loudness-maximised mastering practices (Q3)~\cite{vickers2010loudness,deruty2014dynamic}. In addition, full-track audio NCD saturated near $1.0$ because TAK lacks idempotency and distinct WAV recordings share little exact byte-level repetition~\cite{cilibrasi2005clustering,cebrian2005pitfalls}.

Key limitations include the lossy MP3 source, the sensitivity of NC to recording amplitude, imprecise release years, and the strong North American and European bias of the dataset~\cite{defferrard2017fma}. A potential limitation of the classification experiments is that the stratified data splits were performed at the track level rather than the artist level, which may introduce artist-related data leakage and lead to optimistic estimates of classification performance. Future work should compute intra-track NCD between sliding windows to detect repeated sections~\cite{paulus2010structure}, apply loudness standardisation (such as EBU R~128~\cite{ebu2020r128}), evaluate compact spectral signatures (\texttt{.sig}), and combine NC features with deep audio embeddings~\cite{dieleman2014endtoend,choi2017crnn} on more diverse corpora such as CompMusic~\cite{serra2014compmusic}.

\section*{Data and Code Availability}

The complete source code developed for this study (including the preprocessing pipeline, feature extraction scripts, machine learning models, NCD experiments, and temporal analysis tools) is publicly archived on Zenodo at \url{https://doi.org/10.5281/zenodo.21093070}. The cleaned and restructured FMA metadata files (\texttt{tracks.csv}, \texttt{artists.csv}, \texttt{albums.csv}, and \texttt{genres.csv}) alongside the processing notebook are publicly available on Zenodo at \url{https://doi.org/10.5281/zenodo.23783946}.

\section*{Competing interests}
The authors declare no competing interests.

%\section*{Funding}
%Open access funded by Helsinki University Library. 

%\section{Acknowledgements}

%The authors wish to thank the Finnish Computing Competence Infrastructure (FCCI) for supporting this project with computational and data storage resour**s.

%\printbibliography
\bibliographystyle{abbrv}

\bibliography{references}

%USE THE BELOW OPTIONS IN CASE YOU NEED AUTHOR YEAR FORMAT.
%\bibliographystyle{abbrvnat}
%\bibliography{reference}

\end{document}